\documentclass[prd,twocolumn,superscriptaddress,nofootinbib,floatfix]{revtex4-2}

\usepackage{graphicx}
\graphicspath{{Figs/}}

\usepackage{amsmath}
\usepackage{amssymb}
\usepackage{amsfonts}

\usepackage[T1]{fontenc}
\usepackage{microtype}

\usepackage[usenames,dvipsnames]{xcolor}
\usepackage[colorlinks=true,citecolor=Blue,linkcolor=RubineRed,urlcolor=Blue]{hyperref}

\newcommand{\Tr}{\operatorname{Tr}}
\newcommand{\dd}{\mathrm{d}}
\newcommand{\chit}{\chi_t}
\newcommand{\gdet}{\gamma_{\mathrm{det}}}
\newcommand{\glog}{\gamma_{\mathrm{log}}}

\begin{document}
\raggedbottom

\title{From \(\eta'\) physics to the topological response in a \(U(3)\) holographic QCD model}

\author{Xin-Yi Liu}
\email{liuxinyi23@mails.ucas.ac.cn}
\affiliation{School of Fundamental Physics and Mathematical Sciences, Hangzhou Institute for Advanced Study, UCAS, Hangzhou 310024, China}
\affiliation{Institute of Theoretical Physics, Chinese Academy of Sciences, Beijing 100190, China}
\affiliation{University of Chinese Academy of Sciences, Beijing 100049, China}
\author{Yue-Liang Wu}
\email{ylwu@itp.ac.cn}
\affiliation{School of Fundamental Physics and Mathematical Sciences, Hangzhou Institute for Advanced Study, UCAS, Hangzhou 310024, China}
\affiliation{Institute of Theoretical Physics, Chinese Academy of Sciences, Beijing 100190, China}
\affiliation{University of Chinese Academy of Sciences, Beijing 100049, China}
\affiliation{International Center for Theoretical Physics Asia-Pacific (ICTP-AP), UCAS, Beijing 100190, China}
\author{Zhen Fang}
\email{zhenfang@hnu.edu.cn}
\affiliation{School for Theoretical Physics, School of Physics and Electronics, Hunan University, Changsha 410082, China}
\affiliation{Hunan Provincial Key Laboratory of High-Energy Scale Physics and Applications, Hunan University, Changsha 410082, China}

\begin{abstract}
The axial \(U(1)_A\) anomaly connects the \(\eta\)-\(\eta'\) system, QCD topology, and finite-temperature chiral dynamics, yet these phenomena are difficult to describe consistently within a single tractable framework. We study a \(U(3)\) soft-wall holographic model containing a complex singlet bulk field \(Y\), whose phase represents a topological channel with its boundary value sourcing the QCD topological charge density. Gauge-invariant anomaly interactions couple this channel to the flavor-singlet pseudoscalar mode. We calibrate the bulk parameters against the zero-temperature pseudoscalar spectrum and use the resulting parameter set to calculate pseudoscalar decay and mixing observables, the quark-mass and temperature dependence of the topological susceptibility \(\chi_t\), and the finite-temperature chiral phase structure. The model yields a consistent description of the \(\eta\)-\(\eta'\) system, with the \(\eta'\) carrying larger singlet and topological components. The susceptibility exhibits the expected light-quark screening behavior and decreases across the thermal crossover, with a pseudocritical temperature close to that obtained from the chiral condensate. The Columbia plot exhibits a second-order transition along \(m_l=0\) and crossover behavior throughout the investigated finite-mass region. Together, these results provide a common holographic description of anomaly-sensitive vacuum and finite-temperature observables.
\end{abstract}

\maketitle
\setlength{\dbltextfloatsep}{12pt plus 2pt minus 2pt}
\setlength{\dblfloatsep}{10pt plus 2pt minus 2pt}
\setlength{\textfloatsep}{12pt plus 2pt minus 2pt}
\setlength{\abovedisplayskip}{8pt plus 2pt minus 3pt}
\setlength{\belowdisplayskip}{8pt plus 2pt minus 3pt}

\section{Introduction}

In the chiral limit, the spontaneous breaking of \(SU(3)_L\times SU(3)_R\) produces an octet of Goldstone bosons. If the singlet axial symmetry remained exact after quantization, its spontaneous breaking would produce a ninth light pseudoscalar state. The absence of such a state, reflected in the comparatively large mass of the \(\eta'\), constitutes the long-standing \(U(1)_A\) problem \cite{Weinberg:1975ui}. The \(U(1)_A\) anomaly breaks the singlet axial symmetry at the quantum level and links the singlet pseudoscalar sector to QCD topology. In the large-\(N_c\) limit, the Witten--Veneziano relation makes this connection quantitative by relating the anomaly-induced singlet mass to the pure Yang--Mills topological susceptibility \cite{Witten:1979vv,Veneziano:1979ec}.

This connection makes the topological susceptibility a central observable. It is defined as the curvature of the vacuum energy density with respect to the \(\theta\) angle and equivalently measures fluctuations of the total topological charge per unit spacetime volume. In full QCD, dynamical quarks screen the topological response, and the susceptibility vanishes if any quark is massless \cite{Leutwyler:1992yt}. Its dependence on the quark masses and temperature therefore provides a probe of the anomaly complementary to pseudoscalar spectroscopy \cite{Ding:2026ukq}.

The axial anomaly also plays an important role in finite-temperature chiral dynamics. The order of the chiral transition depends on the number of light flavors, the strange-quark mass, and the effective strength of \(U(1)_A\) breaking near the transition \cite{Pisarski:1983ms}. The quark-mass dependence of the transition is conventionally represented in the Columbia plot \cite{Brown:1990ev,Ding:2015ona,Petreczky:2012rq}. Its structure in the continuum limit and its sensitivity to the anomaly remain under active study \cite{deForcrand:2017cgb,Cuteri:2021ikv,Dini:2021hug,Pelissetto:2013hqa, Fejos:2024bgl,Giacosa:2024orp,Pisarski:2024esv}.

Complementary approaches address different aspects of this physics. Experimental data constrain the pseudoscalar masses and charged-meson decay constants \cite{ParticleDataGroup:2026mpi}. Phenomenological analyses and chiral effective theories describe the \(\eta\)-\(\eta'\) masses, decay constants, and mixing observables \cite{Feldmann:1998vh,Feldmann:1998sh,Feldmann:1999uf,Bickert:2016fgy, Guo:2015xva}. Lattice QCD provides first-principles information on the pseudoscalar sector, topological susceptibility, and thermal crossover \cite{Bali:2021qem,Ottnad:2025zxq,Su:2025ecn,Aoki:2017paw,Borsanyi:2016ksw,Ding:2015ona}. Nevertheless, constructing a single tractable framework that treats these hadronic, topological, and thermal observables consistently remains challenging.

Holographic QCD provides a nonperturbative framework that describes four-dimensional strong-interaction dynamics in terms of a dual higher-dimensional theory \cite{Gubser:1998bc,Witten:1998qj}. Top-down flavor-brane models, most notably the Witten--Sakai--Sugimoto construction, incorporate chiral symmetry breaking and the axial anomaly within a common string-theory framework \cite{Sakai:2004cn,Sakai:2005yt}. Related string-inspired and improved holographic constructions have extended the treatment of flavor and chiral dynamics \cite{Casero:2007ae,Gursoy:2007cb,Gursoy:2007er,Arean:2016hcs}. These models provide important structural insights, although their more constrained formulations are less readily adapted to a simultaneous phenomenological calibration of the observables considered here.

Bottom-up models offer greater flexibility in calibrating background profiles and interaction terms against low-energy QCD data. Hard-wall and soft-wall constructions have been used to describe meson spectra and aspects of chiral symmetry breaking \cite{Erlich:2005qh,DaRold:2005mxj,Karch:2006pv}. Extensions incorporating the \(U(1)_A\) anomaly couple the flavor-singlet quark phase to a separate topological channel, thereby connecting \(\eta\)-\(\eta'\) dynamics with the topological susceptibility \cite{Katz:2007tf,Schafer:2007qy,Giannuzzi:2021euy,Colangelo:2023een}. Recent bottom-up studies have also examined effective \(U(1)_A\) restoration, \(\theta\) dependence, and holographic axion dynamics \cite{Csaki:2026arv,Csaki:2026qjl,Ahmed:2026qzw}.

In our previous work, we extended the improved soft-wall model to \(U(3)\) and introduced a phenomenological determinant interaction to describe the \(\eta\)-\(\eta'\) sector and the Columbia plot \cite{Liu:2026cpr}. In that construction, the anomaly was encoded entirely in the \(X\) sector, without an independent bulk field dual to the topological charge density. The model therefore described anomaly-sensitive pseudoscalar observables and the chiral phase structure but did not allow for a direct calculation of the topological susceptibility.

Here we introduce a complex singlet bulk field \(Y\), whose phase \(a\) represents the pseudoscalar topological channel and shifts under the anomalous axial transformation \cite{Katz:2007tf,Giannuzzi:2021euy}. The anomaly-sensitive interactions depend on the invariant relative phase \(\eta^0-a\), thereby coupling the flavor-singlet pseudoscalar and topological sectors. The response to the boundary value of \(a\) then allows us to extract the full-QCD topological susceptibility.

We calculate the pseudoscalar spectrum, decay constants, mixing angles, and topological susceptibility, including the dependence of the latter on the quark masses and temperature. The same fitted parameter set is used to determine the corresponding Columbia plot. The construction remains phenomenological and does not incorporate a complete pure Yang--Mills topological sector. The results in the large-quark-mass regime must therefore be interpreted in light of this limitation.

The paper is organized as follows. Section~\ref{sec:model} introduces the \(Y\)-extended action, background equations, and coupled pseudoscalar fluctuations. Section~\ref{sec:spectra} defines the spectral observables and presents the results for the pseudoscalar sector. Section~\ref{sec:topology} describes the calculation of the topological susceptibility and discusses its quark-mass and temperature dependence. Section~\ref{sec:columbia} presents the Columbia plot obtained with the same parameter set. Section~\ref{sec:conclusion} summarizes the results and their limitations.

\section{Model setup}
\label{sec:model}

\subsection{Soft-wall background and fields}

We retain the improved soft-wall background and chiral sector of Ref.~\cite{Liu:2026cpr} and summarize the conventions needed for the \(Y\)-extended model. The five-dimensional background metric is given by
\begin{align}
\dd s^2&=e^{2A(z)}
\left[
f(z)\dd t^2-\dd \vec{x}^{\,2}
-\frac{\dd z^2}{f(z)}
\right],
\nonumber\\
A(z)&=-\log z,
\label{eq:ads-black-hole-metric}
\end{align}
where the AdS radius is set to unity. At finite temperature, we adopt the AdS--Schwarzschild blackening factor
\begin{equation}
f(z)=1-\left(\frac{z}{z_h}\right)^4,
\qquad
T=\frac{1}{\pi z_h},
\label{eq:ads-blackening}
\end{equation}
where \(z_h\) denotes the horizon position. The zero-temperature limit is obtained by setting \(f(z)=1\).

The bifundamental scalar \(X\) is dual to the quark bilinear, while the gauge fields \(A_{L,M}\) and \(A_{R,M}\) are dual to the \(U(3)_L\times U(3)_R\) currents. The dilaton profile and effective scalar mass are given by
\begin{equation}
\Phi(z)=\mu_g^2z^2\left(1-e^{-\mu_g^2z^2/4}\right),
\quad
m_5^2(z)=-3-\mu_c^2z^2,
\end{equation}
and the gauge coupling is fixed by the usual matching of the current correlators \cite{Erlich:2005qh,DaRold:2005mxj},
\begin{equation}
g_5^2=\frac{12\pi^2}{N_c}.
\end{equation}

The scalar field is parameterized as
\begin{equation}
X=e^{iT^a\eta^a}\left(\langle X\rangle+S^aT^a\right)e^{iT^a\eta^a},
\qquad
a=0,\ldots,8,
\end{equation}
with
\begin{align}
&T^0=\frac{1}{\sqrt6}\operatorname{diag}(1,1,1),\qquad
T^i=\frac{\lambda^i}{2},\quad i=1,\ldots,8,
\nonumber\\
&\Tr(T^aT^b)=\frac{\delta^{ab}}{2},\quad a,b=0,\ldots,8.
\end{align}
For isospin-symmetric backgrounds, we have
\begin{equation}
\langle X\rangle=
\frac{1}{\sqrt2}
\operatorname{diag}\left(\chi_l,\chi_l,\chi_s\right).
\end{equation}
The profiles \(\chi_l\) and \(\chi_s\) characterize the light- and strange-quark scalar sectors, respectively. Their ultraviolet expansions can be written schematically as
\begin{equation*}
\begin{aligned}
\chi_l&=\frac{1}{\sqrt2}
\left(m_l\zeta z+\cdots+\frac{\sigma_l}{\zeta}z^3+\cdots\right),
\\
\chi_s&=\frac{1}{\sqrt2}
\left(m_s\zeta z+\cdots+\frac{\sigma_s}{\zeta}z^3+\cdots\right),
\end{aligned}
\end{equation*}
where \(\zeta=\sqrt{N_c}/(2\pi)\) \cite{Cherman:2008eh}. The ellipses denote locally determined \(z^2\) and \(z^3\log z\) terms, as well as higher-order terms. The coefficients \(\sigma_l\) and \(\sigma_s\) parameterize the light and strange quark condensates, respectively.

The new ingredient in the model is a complex singlet bulk field \(Y\), parameterized as
\begin{equation}
Y(x,z)=Y_0(z)e^{ia(x,z)/c_Y},
\qquad
c_Y=\frac{\sqrt6}{2}.
\end{equation}
Following Refs.~\cite{Katz:2007tf,Giannuzzi:2021euy}, we introduce \(Y\) as an effective bulk field for the gluonic singlet sector. Its modulus is schematically associated with the scalar gluonic channel \(G_{\mu\nu}G^{\mu\nu}\), whereas its phase \(a\) describes the pseudoscalar topological channel \(G_{\mu\nu}\widetilde G^{\mu\nu}\). No precise microscopic identification of the modulus is required for the present analysis. For the backgrounds considered here, \(Y_0(z)=y_0+\mathcal O(z^3)\).

We adopt the conventional normalization \(Q(x)=(\alpha_s/8\pi)G_{\mu\nu}\widetilde G^{\mu\nu}\) for the QCD topological charge density. The QCD vacuum angle \(\theta\) couples to this operator through \(\int d^4x\,\theta Q\). We adopt the Katz--Schwartz normalization for the corresponding holographic source. Let \(a_0(x)=\lim_{z\to0}a(x,z)\) denote the ultraviolet boundary value of the bulk phase \(a(x,z)\). With \(T^0=I/\sqrt6\), a singlet axial transformation gives \(a_0\to a_0+\alpha^0\) and \(\delta\theta=2\Tr_f(T^0)\alpha^0=\sqrt6\,\alpha^0\). Consequently, \(\theta=\sqrt6\,a_0\). A comparison of the source terms, \(\int d^4x\,a_0J_a=\int d^4x\,\theta Q\), then yields \(J_a=\sqrt6\,Q\). Thus, \(a_0\) sources \(J_a\) rather than \(Q\) directly.

For the isolated \(a\) channel in the ultraviolet regime, subtraction of local contact terms as in Refs.~\cite{Katz:2007tf,Giannuzzi:2021euy} gives
\begin{align}
\Pi_{J_aJ_a}^{\rm holo}(Q^2)
&=-\frac{y_0^2}{12}Q^4\log Q^2+\cdots,
\\
\Pi_{QQ}^{\rm QCD}(Q^2)
&=-\frac{\alpha_s^2}{32\pi^4}Q^4\log Q^2+\cdots ,
\end{align}
where the coefficient in the second line is obtained from the leading perturbative contribution to the QCD operator product expansion of the topological charge density correlator \cite{Shifman:1978bx,Reinders:1981ww}. Since \(\Pi_{J_aJ_a}^{\rm QCD}=6\Pi_{QQ}^{\rm QCD}\), matching the coefficients of the nonlocal logarithmic terms gives
\begin{equation}
y_0=\frac{3}{2\pi^2}\alpha_s.
\end{equation}
This matching relates the ultraviolet value \(y_0\) to the strong coupling \(\alpha_s\) at a given reference scale. In the phenomenological analysis below, however, we treat \(y_0\) as an effective model parameter.

\subsection{Action and anomaly structures}

The field \(Y\) introduces a gluonic phase \(a\) that couples to the quark-singlet phase \(\eta^0\) contained in \(X\). The action is given by
\begin{equation}
\begin{aligned}
S&=\int \dd^5x\,\sqrt{|g|}\,e^{-\Phi(z)}
\Bigg\{
\Tr\bigg[
|DX|^2-m_5^2(z)|X|^2
\\
&\quad{}-\lambda |X|^4
-\frac{1}{4g_5^2}(F_L^2+F_R^2)
\bigg]
\\
&\quad{}+\frac12(D_MY)^\dagger D^MY
+\mathcal L_{\rm anom}
\Bigg\},
\end{aligned}
\label{eq:full-action}
\end{equation}
where the covariant derivative of \(Y\) is defined as in Ref.~\cite{Katz:2007tf},
\begin{align}
D_MY
&=\left[
\partial_M-\frac{i}{N_f}\Tr\!\left(A_{L,M}-A_{R,M}\right)
\right]Y
\nonumber\\
&=\left(\partial_M-i\sqrt{\frac{2}{3}}\,A_M^0\right)Y,
\qquad N_f=3,
\end{align}
with \(A_M=(A_{L,M}-A_{R,M})/2=A_M^aT^a\). In holography, the boundary singlet axial transformation is represented by a five-dimensional gauge transformation. We therefore encode the anomaly through the gauge-invariant relative phase \(\eta^0-a\), rather than through the explicitly \(U(1)_A\)-breaking determinant term used in our previous model. This preserves bulk gauge invariance and ensures that the anomalous boundary Ward identity follows from the bulk constraint; a noninvariant potential would instead introduce an additional model-dependent symmetry-breaking term \cite{Katz:2007tf,Giannuzzi:2021euy,Csaki:2026arv,Csaki:2026qjl}. For \(N_f=3\), the cancellation of axial charges leads to the invariant determinant interaction \((Y^\dagger)^3\det X+\mathrm{H.c.}\). We also introduce a logarithmic phase structure motivated by large-\(N_c\) chiral dynamics \cite{Witten:1980sp} and used in our previous soft-wall construction \cite{Sui:2010ay}. The model-specific weight factor \([\Tr(XX^\dagger)]^2=\mathcal O(z^4)\) softens its ultraviolet behavior, leaving a logarithmic rather than a power-law divergence. The anomaly Lagrangian is given by
\begin{equation}
\begin{aligned}
&\mathcal L_{\rm anom}
=-\gdet\Big[(Y^\dagger)^3\det X
+Y^3\det X^\dagger\Big]
\\
&\quad{}-\glog
\Big[
\Tr\ln(Y^\dagger X)
-\Tr\ln\!\left((Y^\dagger X)^\dagger\right)
\Big]^2
\\
&\qquad\quad{}\times\left[\Tr(XX^\dagger)\right]^2 .
\end{aligned}
\label{eq:anomaly-lagrangian}
\end{equation}
On the branch continuously connected to the real background, the phase dependence of these terms is given by
\begin{equation*}
\begin{aligned}
&(Y^\dagger)^3\det X
\propto e^{i\sqrt6(\eta^0-a)},
\\
&\Tr\ln(Y^\dagger X)-\Tr\ln\!\left((Y^\dagger X)^\dagger\right)
=2i\sqrt6\,(\eta^0-a).
\end{aligned}
\end{equation*}
The relative phase \(\eta^0-a\) is invariant under the transformations \(\eta^0\to\eta^0+\alpha^0\) and \(a\to a+\alpha^0\). The anomaly terms therefore enter the equations of motion for \(\eta^0\) and \(a\) with opposite signs and cancel when the two equations are added, leading to the bulk constraint underlying the Ward identity derived below.

For the real background fields, the logarithmic phase difference vanishes, and the resulting background potential is
\begin{align}
\mathcal V_{\rm vac}=
&\frac{m_5^2}{2}\left(2\chi_l^2+\chi_s^2\right)
+\frac{\lambda}{4}\left(2\chi_l^4+\chi_s^4\right)
\nonumber\\
&\qquad{}+\frac{\gdet}{\sqrt2}Y_0^3\chi_l^2\chi_s.
\end{align}
The corresponding background equations are
\begin{align}
\partial_z\left(fe^{3A-\Phi}\partial_z\chi_l\right)
-\frac12e^{5A-\Phi}\frac{\partial\mathcal V_{\rm vac}}{\partial\chi_l}&=0,
\\
\partial_z\left(fe^{3A-\Phi}\partial_z\chi_s\right)
-e^{5A-\Phi}\frac{\partial\mathcal V_{\rm vac}}{\partial\chi_s}&=0,
\\
\partial_z\left(fe^{3A-\Phi}\partial_zY_0\right)
-e^{5A-\Phi}
6\gdet Y_0^2\det\langle X\rangle&=0.
\end{align}

\subsection{Pseudoscalar fluctuation equations}

We write the longitudinal components of the axial-vector fields as \(A_{\mu,\parallel}^a=\partial_\mu\varphi^a\) and adopt the radial gauge \(A_z^a=0\). Under the linearized axial gauge transformations
\begin{equation}
A_M^b\to A_M^b+\partial_M\alpha^b,
\;
\eta^b\to\eta^b+\alpha^b,
\;
a\to a+\alpha^0,
\end{equation}
the relative singlet phase \(\eta^0-a\) remains invariant. The anomaly kernel associated with the relative phase is given by
\begin{equation}
\begin{aligned}
\mathcal U(z)&=
24\glog\left[\Tr\left(\langle X\rangle\langle X\rangle^\dagger\right)\right]^2
\\
&\quad{}+6\gdet Y_0^3(z)\det\langle X\rangle.
\end{aligned}
\end{equation}

By separating the pion, kaon, and neutral \((0,8)\) sectors, the background matrix entering the pseudoscalar fluctuation equations can be decomposed as
\begin{equation}
\mathbf M_A^2
=M_\pi^2\mathbf 1_{3\times3}
\oplus M_K^2\mathbf 1_{4\times4}
\oplus\mathbf M_{08}^2.
\label{eq:MA-full}
\end{equation}
The diagonal pion and kaon blocks are characterized by
\begin{equation}
M_\pi^2(z)=\chi_l^2(z),
\qquad
M_K^2(z)=\frac14\left[\chi_l(z)+\chi_s(z)\right]^2.
\label{eq:MP-nonsinglet}
\end{equation}
The only nondiagonal flavor block is given by
\begin{equation}
\mathbf M_{08}^2=
\frac13
\begin{pmatrix}
2\chi_l^2+\chi_s^2 & \sqrt2(\chi_l^2-\chi_s^2)\\
\sqrt2(\chi_l^2-\chi_s^2) & \chi_l^2+2\chi_s^2
\end{pmatrix}.
\end{equation}
Thus, the pion and kaon sectors are diagonal, while flavor mixing occurs only between the singlet and octet fields. For \(P=\pi\), the pair \((\varphi^P,\eta^P)\) represents any of the components \(a=1,2,3\); for \(P=K\), it represents any of the components \(a=4,5,6,7\). The corresponding equations of motion are
\begin{align}
&\partial_z\left(e^{A-\Phi}\partial_z\varphi^P\right)
+\frac{2g_5^2e^{3A-\Phi}}{f}M_P^2
\left(\eta^P-\varphi^P\right)=0,
\label{eq:nonsinglet-fluctuation-varphi}
\\
&\partial_z\left(fe^{3A-\Phi}M_P^2\partial_z\eta^P\right)
+\frac{q^2e^{3A-\Phi}}{f}M_P^2
\left(\eta^P-\varphi^P\right)=0.
\label{eq:nonsinglet-fluctuation-eta}
\end{align}
Neither \(a\) nor \(\mathcal U(z)\) enters these nonsinglet channels directly, so the equations retain the same form as in the previous \(U(3)\) model \cite{Liu:2026cpr}. The remaining neutral sector couples to the topological phase. Defining \(\vec\varphi=(\varphi^0,\varphi^8)^T\), \(\vec\eta=(\eta^0,\eta^8)^T\), and \(\mathbf e_0=(1,0)^T\), we obtain
\begin{align}
&\partial_z\left(e^{A-\Phi}\partial_z\vec\varphi\right)
+\frac{2g_5^2e^{3A-\Phi}}{f}\mathbf M_{08}^2(\vec\eta-\vec\varphi)
\nonumber\\
&\qquad{}+\frac{2g_5^2e^{3A-\Phi}Y_0^2}{3f}\mathbf e_0(a-\varphi^0)=0,
\label{eq:neutral-fluctuation-varphi}
\\
&\partial_z\left(fe^{3A-\Phi}\mathbf M_{08}^2\partial_z\vec\eta\right)
+\frac{q^2e^{3A-\Phi}}{f}\mathbf M_{08}^2(\vec\eta-\vec\varphi)
\nonumber\\
&\qquad{}+e^{5A-\Phi}\mathcal U(z)(\eta^0-a)\mathbf e_0=0,
\label{eq:neutral-fluctuation-eta}
\\
&\partial_z\left(\frac{fe^{3A-\Phi}Y_0^2}{3}\partial_z a\right)
+\frac{q^2e^{3A-\Phi}Y_0^2}{3f}(a-\varphi^0)
\nonumber\\
&\qquad{}-e^{5A-\Phi}\mathcal U(z)(\eta^0-a)=0,
\label{eq:neutral-fluctuation-a}
\end{align}
At finite temperature, these equations are derived at vanishing spatial momentum, which is sufficient for the calculation of the static susceptibility at \(q=0\). At zero temperature, setting \(f=1\) restores the Lorentz-invariant form of the equations, with \(q^2=m_n^2\) for the normalizable modes.

\subsection{Anomalous singlet Ward identity}

The singlet projections of the coupled neutral bulk equations imply a radially conserved combination. Specifically, adding Eq.~\eqref{eq:neutral-fluctuation-a} to the singlet projection of Eq.~\eqref{eq:neutral-fluctuation-eta} and subtracting \(q^2/(2g_5^2)\) times the singlet projection of Eq.~\eqref{eq:neutral-fluctuation-varphi} yields
\begin{align}
\partial_z\Bigg[&
fe^{3A-\Phi}\,
\mathbf e_0^T\mathbf M_{08}^2\partial_z\vec\eta
+\frac{fe^{3A-\Phi}Y_0^2}{3}\partial_z a
\nonumber\\
&\quad{}-\frac{q^2e^{A-\Phi}}{2g_5^2}\partial_z\varphi^0
\Bigg]=0.
\label{eq:ward-flux-main}
\end{align}
The radial component of the axial-field equation, obtained by varying \(A_z^0\) before imposing the radial gauge condition, requires the radially conserved quantity in brackets to vanish, as shown in Appendix~\ref{app:ward-identity}. At zero temperature, the infrared boundary conditions, together with the soft-wall suppression, also imply that the integration constant vanishes. Including the gauge-invariant counterterms and taking the ultraviolet limit then yields the renormalized boundary Ward identity
\begin{equation}
\begin{aligned}
\partial_\mu J_A^{0,\mu}
&=
2i\bar qM_q\gamma_5T^0q+\sqrt6\,Q,
\\
M_q&=\operatorname{diag}(m_l,m_l,m_s).
\end{aligned}
\label{eq:ward-identity}
\end{equation}
Equation~\eqref{eq:ward-identity} is the boundary operator form of the bulk constraint and exhibits the standard structure of the anomalous singlet Ward identity. It is consistent with the corresponding soft-wall result of Ref.~\cite{Giannuzzi:2021euy} after accounting for the anomaly kernel and singlet--octet mixing in the present \(Y\)-extended model. The gauge-invariant anomaly interactions ensure that no additional explicitly \(U(1)_A\)-breaking term arises from the \(X\) sector. In Appendix~\ref{app:singlet-current-ren}, we derive Eq.~\eqref{eq:ward-identity} in detail.

\begin{table*}[tp]
\caption{Fitted model parameter set. The parameters \(m_l\), \(m_s\), \(\mu_g\), and \(\mu_c\) are in MeV; \(\lambda\), \(\gdet\), \(\glog\), and \(y_0\) are dimensionless.}
\label{tab:params}
\normalsize
\setlength{\tabcolsep}{6pt}
\begin{ruledtabular}
\begin{tabular}{cccccccc}
\(m_l\) & \(m_s\) & \(\mu_g\) & \(\mu_c\) & \(\lambda\) & \(\gdet\) & \(\glog\) & \(y_0\)\\
\hline
3.96 & 103.4 & 441.3 &
1349.8 & 117.25 & -32.959 & -8.943 & 0.1279
\end{tabular}
\end{ruledtabular}
\end{table*}

\begin{figure*}[tp]
\centering
\includegraphics[width=0.72\textwidth]{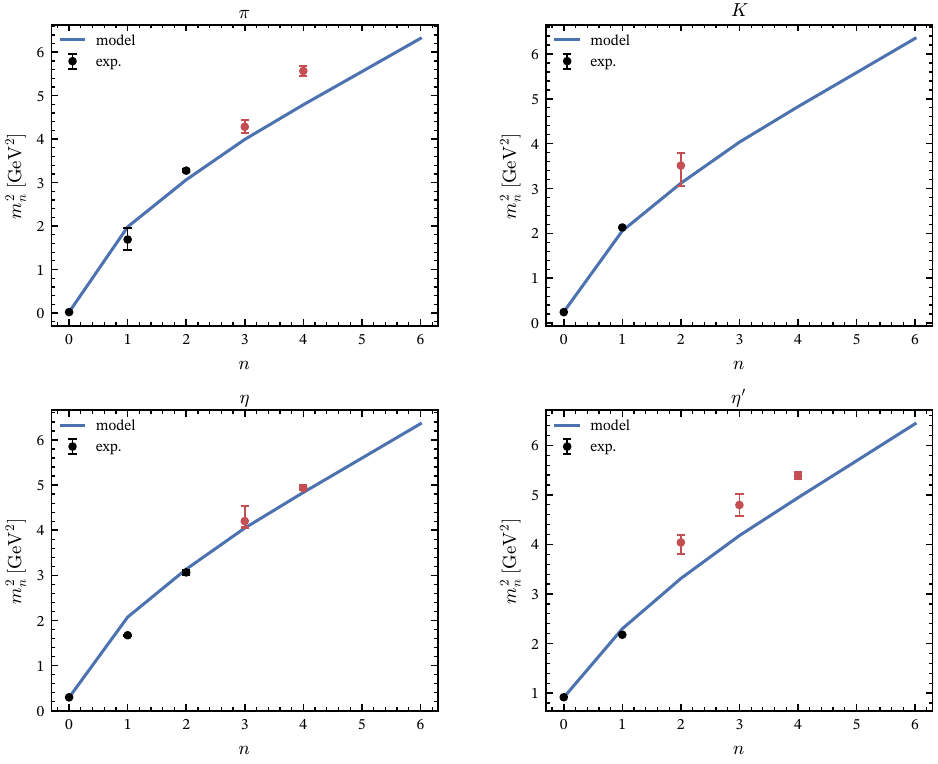}
\caption{Pseudoscalar spectrum predicted by the present model. The solid blue lines denote the model results. Black points represent established experimental states, whereas red points indicate tentative or uncertain assignments.}
\label{fig:pseudoscalar-spectrum}
\end{figure*}

\section{Pseudoscalar spectrum and decay observables}
\label{sec:spectra}

We determine the model parameters by fitting the zero-temperature pseudoscalar spectrum. The resulting parameter set is listed in Table~\ref{tab:params} and is kept fixed in the topological-susceptibility and Columbia-plot analyses presented in Secs.~\ref{sec:topology} and \ref{sec:columbia}. We first examine the masses and wave functions, then discuss the decay constants and mixing parameters, and finally investigate their dependence on the light-quark mass.

\subsection{Pseudoscalar masses and wave functions}

At zero temperature, the pion and kaon spectra are obtained from Eqs.~\eqref{eq:nonsinglet-fluctuation-varphi}--\eqref{eq:nonsinglet-fluctuation-eta}, whereas the \(\eta\) and \(\eta'\) states follow from the coupled neutral system in Eqs.~\eqref{eq:neutral-fluctuation-varphi}--\eqref{eq:neutral-fluctuation-a}. The normalizable modes satisfy source-free ultraviolet boundary conditions,
\begin{equation}
\begin{gathered}
\eta_n^b=\varphi_n^b=0,\qquad a_n=0
\qquad (z\to0),\\
\partial_z\eta_n^b=\partial_z\varphi_n^b=0,
\qquad \partial_z a_n=0
\qquad (z\to\infty),\\
b=0,\ldots,8.
\end{gathered}
\label{eq:pseudoscalar-boundary-conditions}
\end{equation}

Figure~\ref{fig:pseudoscalar-spectrum} and Table~\ref{tab:pseudo-masses} compare the fitted spectrum with the experimental assignments. The predicted masses agree well with the established states, while the comparison is less conclusive for higher radial excitations whose experimental assignments remain uncertain.

\begin{table*}[tp]
\caption{Pseudoscalar masses predicted by the fitted model compared with the experimental values compiled in Ref.~\cite{ParticleDataGroup:2026mpi}. All entries are in MeV. A dagger marks states with limited experimental confirmation or uncertain classification.}
\label{tab:pseudo-masses}
\small
\begin{ruledtabular}
\begin{tabular}{ccccccccc}
\(n\) & \(\pi\) exp. & Model & \(K\) exp. & Model
& \(\eta\) exp. & Model & \(\eta'\) exp. & Model\\
\hline
0 & 139.57 & 139.5 & 493.677 & 498.8 & 547.862 & 544.8 & 957.78 & 955.5\\
1 & \(1300\pm100\) & 1407.6 & 1460 & 1433.6 & \(1294\pm4\) & 1441.0 & \(1476\pm4\) & 1516.1\\
2 & \(1810^{+9}_{-11}\) & 1750.6 & \(1874^{+73}_{-123}{}^{\dagger}\) & 1766.1 & \(1751\pm15\) & 1771.2 & \(2010^{+35}_{-60}{}^\dagger\) & 1820.3\\
3 & \(2070\pm35^\dagger\) & 1998.5 & \(\cdots\) & 2008.5 & \(2050^{+81}_{-35}{}^\dagger\) & 2012.0 & \(2190\pm50^\dagger\) & 2044.3\\
4 & \(2360\pm25^\dagger\) & 2188.9 & \(\cdots\) & 2196.6 & \(2221^{+13}_{-10}{}^\dagger\) & 2199.3 & \(2320\pm15^\dagger\) & 2223.3
\end{tabular}
\end{ruledtabular}
\end{table*}

\begin{figure*}[tp]
\centering
\includegraphics[width=0.81\textwidth]{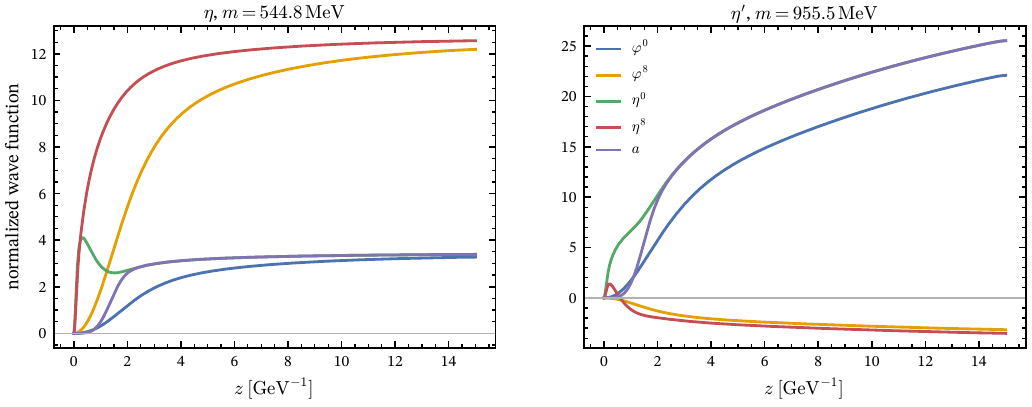}
\caption{Wave functions of the \(\eta\) and \(\eta'\) ground states in the original bulk variables. The curves show their singlet, octet, and topological components.}
\label{fig:wavefunctions}
\end{figure*}

Figure~\ref{fig:wavefunctions} shows the five coupled wave-function components of the ground-state \(\eta\) and \(\eta'\) mesons. The \(\eta\) is predominantly octet, whereas the \(\eta'\) has larger singlet and topological components. This contrast is consistent with the stronger anomaly-induced mass shift of the \(\eta'\). Toward the infrared, the \(\eta^0\) and \(a\) profiles approach each other, resembling the phase locking observed in the large-\(\kappa\) limit of Ref.~\cite{Katz:2007tf}.

\subsection{Decay constants and mixing}
\setlength{\abovedisplayskip}{6pt plus 2pt minus 2pt}
\setlength{\belowdisplayskip}{6pt plus 2pt minus 2pt}

The calculation of decay constants and mixing angles requires canonically normalized bulk modes. For the pion and kaon channels, normalization of the quadratic action gives
\begin{equation}
\begin{aligned}
1&=\int dz\,\Big[
\frac{e^{A-\Phi}}{g_5^2}(\partial_z\varphi_n)^2
\\
&\quad{}+e^{3A-\Phi}W_P(z)(\eta_n-\varphi_n)^2
\Big],
\end{aligned}
\label{eq:decay-norm-pik}
\end{equation}
where \(W_\pi=2\chi_l^2\) and \(W_K=(\chi_l+\chi_s)^2/2\). Defining \(\Delta_n^i=\eta_n^i-\varphi_n^i\), the normalization condition for the neutral singlet-octet-topological sector becomes
\begin{align}
1&=\int dz\,\Bigg\{
\frac{e^{A-\Phi}}{g_5^2}
\left[(\partial_z\varphi_n^0)^2+(\partial_z\varphi_n^8)^2\right]
\nonumber\\
&\quad{}+2e^{3A-\Phi}\Bigg[
\frac{2\chi_l^2+\chi_s^2}{3}(\Delta_n^0)^2
\nonumber\\
&\qquad{}+\frac{2\sqrt2(\chi_l^2-\chi_s^2)}{3}
\Delta_n^0\Delta_n^8
\nonumber\\
&\qquad{}+\frac{\chi_l^2+2\chi_s^2}{3}(\Delta_n^8)^2
+\frac{Y_0^2}{3}(a_n-\varphi_n^0)^2
\Bigg]\Bigg\}.
\label{eq:decay-norm-singlet}
\end{align}

For the nonsinglet generators, the effective axial mass vanishes at the AdS boundary, and the normalizable profiles have the usual asymptotic behavior \(\varphi_n^a=c_n^az^2+\cdots\). The corresponding decay constants are given by
\begin{equation}
f_n^a=
\left.
\frac{1}{g_5^2}e^{A-\Phi}\partial_z\varphi_n^a
\right|_{z\to0},
\qquad a=1,\ldots,8.
\label{eq:decay-constant-extraction}
\end{equation}

By contrast, the singlet current requires a separate ultraviolet treatment when \(Y_0\to y_0\neq0\). The \(Y\)-sector St\"uckelberg coupling then generates a nonzero ultraviolet mass,
\begin{equation}
m_{0,\mathrm{UV}}^2=\frac{2g_5^2y_0^2}{3},
\quad
\nu=\sqrt{1+m_{0,\mathrm{UV}}^2},
\quad
\delta=\nu-1.
\label{eq:singlet-current-indices}
\end{equation}
Consequently, the singlet longitudinal field exhibits the asymptotic behavior of an AdS vector field with a nonzero ultraviolet mass and requires holographic renormalization \cite{Mueck:1998iz,Martelli:2002sp,Jimenez-Alba:2014iia}. Its two independent homogeneous radial solutions scale as \(z^{-\delta}\) and \(z^{2+\delta}\). For a source-free normalizable pseudoscalar state, we have
\begin{equation}
\varphi_P^0(z)=c_P^0z^{2+\delta}+j_{P,4}^0z^4+\cdots,
\qquad P=\eta,\eta',
\label{eq:singlet-normalizable-series}
\end{equation}
where the coupled ultraviolet equations determine the \(z^4\) term locally, while \(c_P^0\) is the independent singlet response. After holographic renormalization and finite current matching, the singlet decay constant is given by
\begin{equation}
f_P^0(\mu)
=
\frac{2\nu}{g_5^2}\mu^{-\delta}c_P^0.
\label{eq:singlet-decay-renormalized}
\end{equation}
Appendix~\ref{app:singlet-current-ren} provides a detailed derivation of the counterterm subtraction and Eqs.~\eqref{eq:singlet-normalizable-series}--\eqref{eq:singlet-decay-renormalized}. We use \(\mu=1\,\mathrm{GeV}\) as the reference scale for the finite model-current convention. The singlet-current renormalization adopted here requires \(0<\delta<1\), corresponding to \(0<g_5^2y_0^2<9/2\), as discussed in Appendix~\ref{app:singlet-current-ren}.

We adopt the two-angle singlet-octet parameterization of Ref.~\cite{Feldmann:1999uf},
\begin{equation}
\begin{pmatrix}
f_\eta^8 & f_\eta^0\\
f_{\eta'}^8 & f_{\eta'}^0
\end{pmatrix}
=
\begin{pmatrix}
f_8\cos\theta_8 & -f_0\sin\theta_0\\
f_8\sin\theta_8 & f_0\cos\theta_0
\end{pmatrix},
\end{equation}
from which we obtain
\begin{align}
f_8&=\sqrt{(f_\eta^8)^2+(f_{\eta'}^8)^2},
&
{\rm tan}\ \theta_8&=\frac{f_{\eta'}^8}{f_\eta^8},
\nonumber\\
f_0&=\sqrt{(f_\eta^0)^2+(f_{\eta'}^0)^2},
&
{\rm tan}\ \theta_0&=-\frac{f_\eta^0}{f_{\eta'}^0}.
\label{eq:mixing-angle-extraction}
\end{align}
The minus sign in the last relation follows from the convention adopted in the two-angle parameterization. A common finite rescaling of the singlet current changes \(f_0\) but leaves \(\theta_0\) unchanged.

At the fitted parameter point, Eq.~\eqref{eq:singlet-current-indices} gives \(\delta=0.1961\), which lies within the allowed range for the finite-source prescription. Table~\ref{tab:decay-constants} lists the decay constants, with the singlet entries evaluated using the finite model-current convention at \(\mu=1\,\mathrm{GeV}\). Direct experimental values are available for \(f_\pi\) and \(f_K\), while Table~\ref{tab:mixing-params} compares the resulting singlet-octet parameters with phenomenological and lattice-QCD determinations.

\begin{table}[tbp]
\centering
\begin{minipage}{\columnwidth}
\caption{Pseudoscalar decay constants obtained in the present model. The experimental values for \(f_\pi\) and \(f_K\) follow the convention used in Ref.~\cite{Liu:2026cpr}. The singlet entries use the adopted finite model-current normalization at \(\mu=1\,\mathrm{GeV}\). All entries are in MeV.}
\label{tab:decay-constants}
\begin{ruledtabular}
\begin{tabular}{lcc}
Quantity & Exp. & This work\\
\hline
\(f_\pi\) & 92.3 & 91.74\\
\(f_K\) & 110 & 100.90\\
\(f_{\eta}^{8}\) & \(\cdots\) & 99.53\\
\(f_{\eta}^{0}\) & \(\cdots\) & 18.49\\
\(f_{\eta'}^{8}\) & \(\cdots\) & -29.64\\
\(f_{\eta'}^{0}\) & \(\cdots\) & 113.54
\end{tabular}
\end{ruledtabular}
\end{minipage}
\end{table}

\begin{table}[tbp]
\centering
\begin{minipage}{\columnwidth}
\caption{Singlet-octet decay constants and mixing angles obtained in the present model. Decay constants are in MeV and angles are in degrees. Phenomenological and lattice-QCD comparison values are taken from Refs.~\cite{Feldmann:1999uf,Bali:2021qem}. The lattice singlet value is quoted in the \(\overline{\mathrm{MS}}\) scheme at \(2\,\mathrm{GeV}\), whereas the present results use the adopted finite model-current convention at \(1\,\mathrm{GeV}\).}
\label{tab:mixing-params}
\footnotesize
\begin{ruledtabular}
\begin{tabular}{lccc}
Quantity & Phen. & Lattice & This work\\
\hline
\(f_8\) & \(116\pm4\) & \(115\pm2.8\) & 103.85\\
\(f_0\) & \(108\pm3\) & \(100.1\pm3.0\) & 115.03\\
\(\theta_8\) & \(-21.2^\circ\pm1.6^\circ\) & \(-25.8^\circ\pm2.3^\circ\) & \(-16.58^\circ\)\\
\(\theta_0\) & \(-9.2^\circ\pm1.7^\circ\) & \(-8.1^\circ\pm1.8^\circ\) & \(-9.25^\circ\)
\end{tabular}
\end{ruledtabular}
\end{minipage}
\end{table}

The calculated value of \(f_\pi\) is close to the experimental value, whereas \(f_K\) is slightly lower. With the adopted normalization, we find \(\lvert f_\eta^8\rvert>\lvert f_\eta^0\rvert\) and \(\lvert f_{\eta'}^0\rvert>\lvert f_{\eta'}^8\rvert\), consistent with the larger octet component of the \(\eta\) and the larger singlet component of the \(\eta'\) in Fig.~\ref{fig:wavefunctions}. The model also yields a value of \(\theta_0\) close to the quoted comparison values, while the differences in \(f_8\) and \(\theta_8\) indicate a larger residual discrepancy in the octet decay sector.

\subsection{Quark-mass dependence}

\begin{figure}[htbp!]
\centering
\includegraphics[width=\columnwidth]{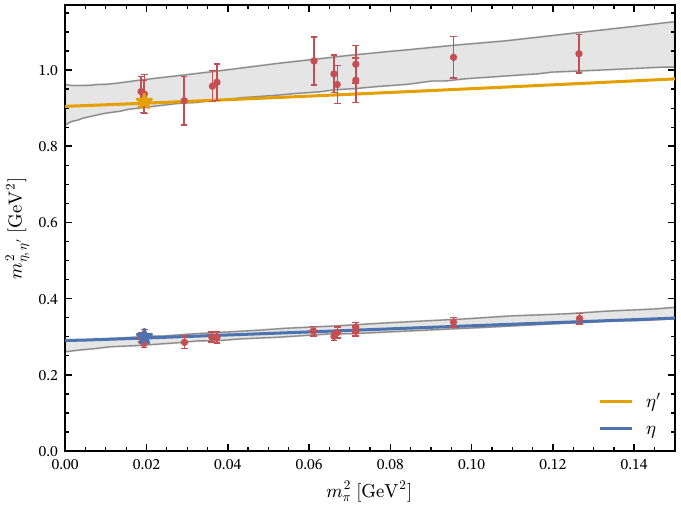}
\caption{Light-quark-mass dependence of \(m_\eta^2\) and \(m_{\eta'}^2\) at fixed strange-quark mass, plotted as functions of \(m_\pi^2\). The blue and yellow curves represent the model results for the \(\eta\) and \(\eta'\), respectively. The red lattice-QCD points and gray bands are taken from Ref.~\cite{Ottnad:2025zxq}; the stars indicate the physical values reported by the Particle Data Group \cite{ParticleDataGroup:2026mpi}.}
\label{fig:eta-mass-trajectory}
\end{figure}

As a further test of the fitted pseudoscalar sector, we vary the light-quark mass while keeping the strange-quark mass fixed. Figure~\ref{fig:eta-mass-trajectory} shows the resulting trajectories of \(m_\eta^2\) and \(m_{\eta'}^2\) as functions of \(m_\pi^2\). This representation probes the anomaly-induced mass splitting between the \(\eta\) and \(\eta'\) states away from the physical point and allows for a direct comparison with lattice-QCD results.

{The \(\eta\) trajectory shows good overall agreement with the lattice-QCD band. The \(\eta'\) trajectory is compatible with the lattice results near the physical point but exhibits a weaker dependence on the light-quark mass, falling below the lattice band at larger pion masses.} The nonzero intercepts in the limit \(m_\pi^2\to0\) are consistent with a finite strange-quark mass, while the anomaly interaction provides an additional mass shift for the \(\eta'\).

\section{Topological susceptibility}
\label{sec:topology}

\subsection{Bulk response to the topological source}

To calculate \(\chit\), we introduce a boundary source for the topological phase \(a\) and solve the coupled bulk-to-boundary problem using the matrix formalism of Refs.~\cite{Kaminski:2009dh,Giannuzzi:2021euy},
\begingroup
\small
\setlength{\thickmuskip}{3mu}
\begin{align}
\Psi(q,z)=
\begin{pmatrix}
\varphi^0\\
\eta^0\\
a\\
\varphi^8\\
\eta^8
\end{pmatrix}
&=H(q,z)\Psi^{(0)}(q),\;
\Psi^{(0)}(q)=
\begin{pmatrix}
0\\
0\\
a_0(q)\\
0\\
0
\end{pmatrix}.
\end{align}
\endgroup
In this convention, \(a_0\) is the only nonzero boundary source and couples to \(J_a=\sqrt6\,Q\). The corresponding bulk profiles are
\begin{align}
\varphi^0&=H_{02}a_0,&
\eta^0&=H_{12}a_0,&
a&=H_{22}a_0,
\nonumber\\
\varphi^8&=H_{32}a_0,&
\eta^8&=H_{42}a_0.
\end{align}
At zero momentum, \(q_\mu=0\), \(H_{02}\) and \(H_{32}\) drop out of the equations for the three phases. We therefore need only \(H_{12}\), \(H_{22}\), and \(H_{42}\) to calculate \(\chit\). The ultraviolet boundary conditions are
\begin{equation}
H_{12}=H_{42}=0,
\quad
H_{22}=1
\quad (z\to0).
\end{equation}
At zero temperature, the infrared boundary conditions are
\begin{equation}
\partial_zH_{12}=\partial_zH_{22}=\partial_zH_{42}=0
\qquad (z\to\infty).
\end{equation}
At finite temperature, these conditions are replaced by regularity at the black-hole horizon. We define
\begingroup
\setlength{\thickmuskip}{3mu}
\begin{equation}
K_{ij}=fe^{3A-\Phi}M_{ij},\,
K_a=\frac{fe^{3A-\Phi}Y_0^2}{3},\,
W=e^{5A-\Phi}\mathcal U .
\end{equation}
\endgroup
The resulting zero-momentum equations are
\begin{align}
\partial_z\left(K_{00}\partial_zH_{12}
  +K_{08}\partial_zH_{42}\right)
&+W(H_{12}-H_{22})=0,
\\
\partial_z\left(K_a\partial_zH_{22}\right)
&-W(H_{12}-H_{22})=0,
\\
\partial_z\left(K_{08}\partial_zH_{12}
  +K_{88}\partial_zH_{42}\right)
&=0.
\end{align}
Although no boundary sources are introduced for the other fields, the mixing terms induce nonzero bulk profiles \(H_{12}\) and \(H_{42}\). These profiles represent responses to \(a_0\), rather than independent boundary sources.

The regulated, unrenormalized zero-momentum on-shell action kernel is
\begin{equation}
\begin{aligned}
\mathcal B_{aa}^{\rm reg}(\epsilon)
=\Big[
&K_aH_{22}\partial_zH_{22}
\\
&{}+H_{12}\left(K_{00}\partial_zH_{12}
  +K_{08}\partial_zH_{42}\right)
\\
&{}+H_{42}\left(K_{08}\partial_zH_{12}
  +K_{88}\partial_zH_{42}\right)
\Big]_{z=\epsilon}.
\end{aligned}
\end{equation}
The source normalization must then be converted to that of the topological charge density. Since \(a_0\) sources \(J_a=\sqrt6\,Q\), the regulated correlator obtained from the quadratic action satisfies \(\Pi_{J_aJ_a}^{\rm reg}=2\mathcal B_{aa}^{\rm reg}\), and hence
\begin{equation}
\Pi_{QQ}^{\rm reg}=\frac13\mathcal B_{aa}^{\rm reg}.
\end{equation}
At a finite ultraviolet cutoff, the corresponding regulated susceptibility is therefore
\begin{equation}
\chit^{\rm reg}(\epsilon)
=-\frac13\mathcal B_{aa}^{\rm reg}(\epsilon).
\end{equation}
It contains local ultraviolet divergences and thus does not have a finite limit as \(\epsilon\to0\) before holographic renormalization.

\subsection{Holographic renormalization}

Following the standard holographic-renormalization procedure \cite{deHaro:2000vlm,Skenderis:2002wp}, the local ultraviolet divergences are cancelled by local boundary counterterms. In the present model, gauge invariance requires the phase-dependent counterterm to involve the relative combination \(\eta^0-a\). The determinant and logarithmic terms in \(\mathcal U\) generate power-law and logarithmic divergences, respectively. Their combined contribution to the zero-momentum action kernel is
\begin{equation}
\begin{aligned}
&\mathcal B_{aa,\mathcal U}^{\rm ct}(\epsilon)
=\sqrt{|\gamma(\epsilon)|}e^{-\Phi(\epsilon)}
\biggl[-6\gdet Y_0^3\det\langle X\rangle
\\
&\quad{}+24\glog
\bigl[\Tr(\langle X\rangle\langle X\rangle^\dagger)\bigr]^2
\log\epsilon
\biggr]_{z=\epsilon}
(H_{12}-H_{22})^2 .
\end{aligned}
\end{equation}
The divergent subtraction does not determine the remaining finite zero-momentum contact term. We therefore allow for a finite shift of the form
\begin{align}
&\mathcal B_{aa,\rm fin}^{\rm ct}(\epsilon)
=\sqrt{|\gamma(\epsilon)|}e^{-\Phi(\epsilon)}b_{\rm ct}\,
\nonumber\\
&\qquad\Tr\!\left[
|\langle X\rangle|^4
\right]_{z=\epsilon}
\left(H_{12}-H_{22}\right)^2 .
\end{align}
The single-trace quartic term specifies a finite-contact convention rather than an additional divergent subtraction. We treat \(b_{\rm ct}\) as a phenomenological parameter in the susceptibility calculation. In the results below, it is fixed at \(b_{\rm ct}=-211.154\) and kept unchanged throughout both the quark-mass and temperature scans.

The renormalized action kernel is then given by
\begin{equation}
\mathcal B_{aa}^{\rm ren}(0)=
\lim_{\epsilon\to0}
\left[
\mathcal B_{aa}^{\rm reg}(\epsilon)
+\mathcal B_{aa,\mathcal U}^{\rm ct}(\epsilon)
+\mathcal B_{aa,\rm fin}^{\rm ct}(\epsilon)
\right],
\end{equation}
and the physical susceptibility is
\begin{equation}
\chit=-\Pi_{QQ}^{\rm ren}(0)
=-\frac13\mathcal B_{aa}^{\rm ren}(0).
\end{equation}
The ultraviolet expansion and the derivation of the counterterm subtraction are presented in Appendix~\ref{app:chi-ren}. Therefore, absolute numerical values of \(\chit\) should be quoted only together with the specified subtraction and finite-contact conventions.

For the fitted parameters listed in Table~\ref{tab:params}, our model gives the following zero-temperature susceptibility at the physical point:
\begin{equation}
\chit^{1/4}=77.1\,\mathrm{MeV}.
\label{eq:chi-physical}
\end{equation}
This value is numerically close to the isospin-symmetric results from lattice QCD and chiral perturbation theory. Specifically, lattice-QCD determinations give \(\chit^{1/4}=78.1(1.9)(1.0)\,\mathrm{MeV}\)~\cite{Borsanyi:2016ksw} and \(77.1(1.1)\,\mathrm{MeV}\)~\cite{Aoki:2017paw}, while NLO chiral perturbation theory yields \(77.8(4)\,\mathrm{MeV}\) \cite{GrillidiCortona:2015jxo,Athenodorou:2022aay}. 

\begin{figure*}[tp]
\centering
\includegraphics[width=0.96\textwidth]{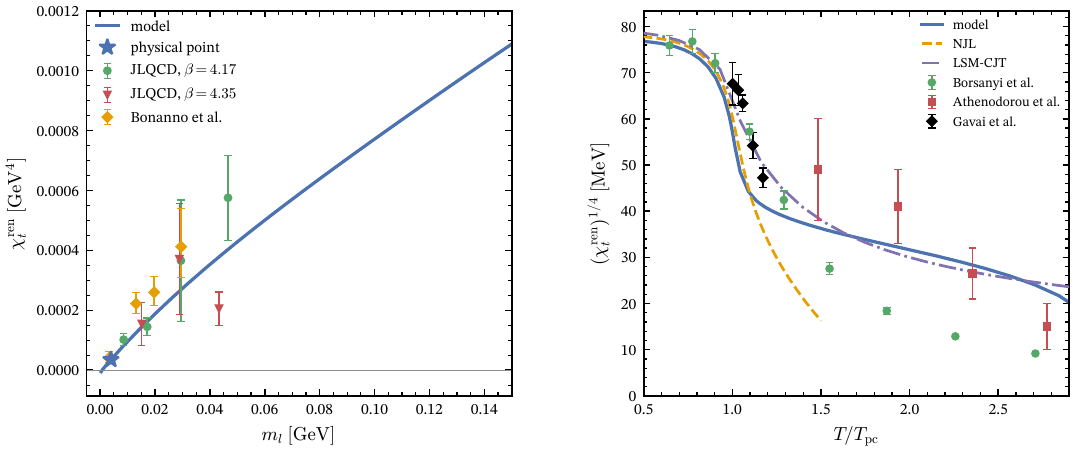}
\caption{Mass and temperature dependence of the renormalized topological susceptibility in the present model. Both panels use the fixed value of \(b_{\rm ct}\) specified in the text. Left: \(\chi_t^{\rm ren}\) as a function of the light-quark mass at fixed \(m_s\), together with lattice reference points from Refs.~\cite{Aoki:2017paw,Bonanno:2023xkg}. The star marks the fitted physical point listed in Table~\ref{tab:params}. Right: \((\chi_t^{\rm ren})^{1/4}\) as a function of normalized temperature, together with lattice reference points from Refs.~\cite{Borsanyi:2016ksw,Athenodorou:2022aay,Gavai:2024mcj} and NJL and LSM-CJT results from Refs.~\cite{Carlomagno:2025ayh,Kawaguchi:2020qvg}. The model curve is normalized by \(T_{\rm pc}^{\sigma}\simeq176.2\,\mathrm{MeV}\), determined from the chiral-condensate crossover in Sec.~\ref{sec:columbia}. The lattice data use their respective reference temperatures, while the NJL and LSM-CJT curves retain the normalized temperature coordinates used in the original figures.}
\label{fig:chi-dependence}
\end{figure*}
\setlength{\abovedisplayskip}{8pt plus 2pt minus 3pt}
\setlength{\belowdisplayskip}{8pt plus 2pt minus 3pt}

\subsection{Mass dependence}

Within the mass range displayed in the left panel of Fig.~\ref{fig:chi-dependence}, \(\chit\) decreases to a small value as \(m_l\) is reduced. This behavior is consistent with the light-quark screening expected from the Leutwyler--Smilga relation~\cite{Leutwyler:1992yt} and is in good qualitative agreement with the available lattice data~\cite{Aoki:2017paw,Bonanno:2023xkg}. The larger-mass part of the curve, however, is an extrapolation for which no corresponding lattice benchmark is shown in Fig.~\ref{fig:chi-dependence}.

At larger \(m_l\), the fixed-\(m_s\) curve turns downward. An auxiliary scan with degenerate quark masses, \(m_l=m_s\), shows that this limitation persists as all quark masses are increased: \(\chit\) eventually decreases over the extended mass range explored. This behavior does not represent a controlled approach to the pure Yang--Mills limit. When all quarks decouple, the susceptibility should instead approach a finite, positive Yang--Mills value. A recent \(SU(3)\) calculation gives \(\chi_{\rm YM}^{1/4}=198.1(0.7)(2.7)\,\mathrm{MeV}\) \cite{Durr:2025qtq}. The large-mass behavior therefore reveals a limitation of the present model extrapolation. Consequently, the full-QCD susceptibility calculated here cannot be used to directly test the Witten--Veneziano relation, which requires the pure Yang--Mills susceptibility \cite{Witten:1979vv,Veneziano:1979ec}.

\subsection{Temperature dependence}

At finite temperature, we solve the same coupled zero-momentum system on the temperature-dependent black-hole and chiral backgrounds, imposing regularity at the horizon. The resulting susceptibility decreases rapidly across the thermal crossover, as shown in the right panel of Fig.~\ref{fig:chi-dependence}. The calculation employs the same ultraviolet subtraction and fixed finite-contact convention as in the quark-mass scan.

The lattice-QCD, effective-model, and present results in the right panel of Fig.~\ref{fig:chi-dependence} exhibit the same qualitative decrease with temperature. However, the present model and the NJL result of Carlomagno et al.~\cite{Carlomagno:2025ayh} show a sharper decrease near the crossover. A similarly rapid suppression was found in the soft-wall analysis of Ref.~\cite{Ahmed:2026qzw}, where \(\chit\) was reconstructed from Ward--Takahashi relations among fermionic susceptibilities rather than calculated using an independent bulk field dual to the topological density.

\section{Finite-temperature phase structure}
\label{sec:columbia}

\subsection{Thermal chiral condensates}

We determine the finite-temperature backgrounds by solving the three coupled equations for \(\chi_l(z,T)\), \(\chi_s(z,T)\), and \(Y_0(z,T)\) introduced in Sec.~\ref{sec:model}, using the AdS--Schwarzschild geometry given by Eqs.~\eqref{eq:ads-black-hole-metric} and \eqref{eq:ads-blackening}. The fitted parameter \(y_0\) fixes the leading ultraviolet coefficient of \(Y_0\). The logarithmic relative-phase interaction vanishes on the real background and therefore does not contribute directly to these equations. We extract \(\sigma_l(T)\) and \(\sigma_s(T)\) from the ultraviolet expansions given in Sec.~\ref{sec:model}.

The order of the transition is determined from the thermal condensate branches. A discontinuity accompanied by coexisting branches signals a first-order transition. At a second-order transition, the condensate remains continuous but exhibits nonanalytic critical behavior, whereas a smooth evolution without a thermodynamic singularity is classified as a crossover.

\begin{figure}[htbp!]
\centering
\includegraphics[width=\columnwidth]{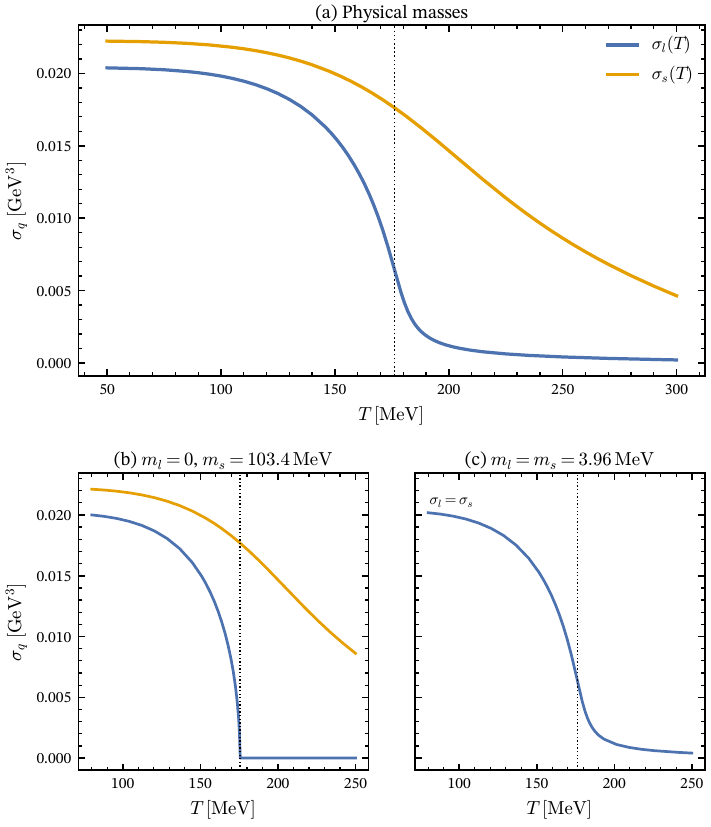}
\caption{Temperature dependence of the light (blue) and strange (yellow) condensates. Panel (a) shows the results at the fitted physical quark masses, with \(T_{\rm pc}^{\sigma}\simeq176.2\,\mathrm{MeV}\). Panel (b) shows the chiral-axis result at \(m_l=0\) and \(m_s\simeq103.4\,\mathrm{MeV}\), corresponding to a second-order transition. Panel (c) shows the equal-mass result at \(m_l=m_s\simeq3.96\,\mathrm{MeV}\), corresponding to a crossover. The dotted lines indicate the transition or pseudocritical temperatures.}
\label{fig:sigma-transition-examples}
\end{figure}

Figure~\ref{fig:sigma-transition-examples}(a) shows the result at the physical point. The light-quark condensate decreases rapidly but continuously, while the strange-quark condensate varies more gradually; both behaviors are characteristic of a crossover. The fitted zero-temperature coefficients give \(\sigma_s/\sigma_l\simeq1.09\), which is close to the lattice estimate \(\langle\bar s s\rangle/\langle\bar l l\rangle=1.08(16)\) \cite{McNeile:2012xh}. Panels (b) and (c) show two additional choices of quark masses. In panel (b), \(m_l=0\) while \(m_s\simeq103.4\,\mathrm{MeV}\); \(\sigma_l\) vanishes continuously, whereas \(\sigma_s\) remains finite and varies smoothly, indicating a second-order transition. In panel (c), \(m_l=m_s\), and flavor symmetry requires \(\sigma_l=\sigma_s\). The common condensate evolves smoothly through a crossover.

At the physical point, the inflection point of \(\sigma_l(T)\) gives \(T_{\rm pc}^{\sigma}\simeq176.2\,\mathrm{MeV}\), whereas the steepest decrease in \(\chi_t(T)\) gives \(T_{\rm pc}^{\chi_t}\simeq175.4\,\mathrm{MeV}\). The two scales differ by about \(0.8\,\mathrm{MeV}\) and characterize the same crossover region rather than distinct thermodynamic transitions. Lattice calculations likewise indicate strong temperature dependence of topological and \(U(1)_A\) observables near the pseudocritical region \cite{JLQCD:2024xey}. The small difference \(T_{\rm pc}^{\chi_t}<T_{\rm pc}^{\sigma}\) found here is a feature of the fitted model and the adopted definitions, rather than a universal ordering of QCD pseudocritical temperatures.

\subsection{Quark-mass dependence of the transition order}

\begin{figure}[htbp!]
\centering
\includegraphics[width=\columnwidth]{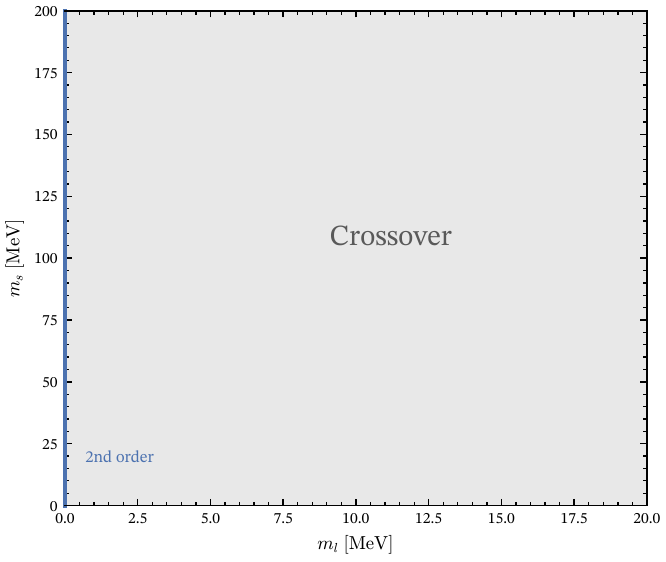}
\caption{Columbia plot obtained from the fitted model. The blue line denotes the second-order transition along the \(m_l=0\) axis, while the gray region represents crossover behavior throughout the investigated finite-mass region.}
\label{fig:columbia}
\end{figure}

The Columbia plot organizes the thermal transition according to the light- and strange-quark masses \cite{Pisarski:1983ms,Brown:1990ev,Ding:2015ona}. At the resolution of the mass scan shown in Fig.~\ref{fig:columbia}, we find a second-order transition at the sampled points along the \(m_l=0\) axis and crossover behavior at all sampled points with \(m_l>0\).

The low-mass corner remains sensitive to both continuum extrapolation and the treatment of the anomaly. Lattice studies find that the first-order region observed on coarse lattices shrinks substantially toward the continuum limit \cite{deForcrand:2017cgb,Cuteri:2021ikv}. Current results are compatible with a second-order three-flavor chiral limit \cite{Cuteri:2021ikv,Dini:2021hug}, although a narrow first-order region has not been ruled out \cite{Cuteri:2021ikv,Zhang:2026zpa}. Effective descriptions similarly indicate that the order of the transition can depend sensitively on the form of the \(U(1)_A\)-anomaly interactions \cite{Fejos:2022mso,Giacosa:2024orp,Pisarski:2024esv}. In contrast, the Type-B and Type-C anomaly constructions considered in our previous work produced a first-order region in the low-mass corner \cite{Liu:2026cpr}, whereas no such region is resolved in the mass scan shown in Fig.~\ref{fig:columbia}.

\section{Conclusion and outlook}
\label{sec:conclusion}

We have extended our \(U(3)\) soft-wall holographic model \cite{Liu:2026cpr} by introducing a complex singlet field \(Y\) whose phase couples to the flavor-singlet pseudoscalar mode. The boundary value of this phase provides an independent topological source, allowing us to calculate the topological susceptibility \(\chit\) directly. The gauge-invariant anomaly interactions also reproduce the standard anomalous singlet Ward identity of the boundary theory without introducing an additional explicitly \(U(1)_A\)-breaking contribution from the \(X\) sector.

We calibrate the bulk parameters against the zero-temperature pseudoscalar spectrum, including the ground states and selected radial excitations. The resulting wave functions show that the \(\eta\) is predominantly octet, whereas the \(\eta'\) has larger singlet and topological components. The decay constants and mixing angles support this picture and broadly agree with the available determinations, although some tension remains in the octet sector.

We use the same bulk parameters to study the quark-mass and temperature dependence of \(\chit\). In the low-mass region of Fig.~\ref{fig:chi-dependence}, the model reproduces the overall screening trend observed in lattice QCD, with \(\chit\) decreasing as the light-quark mass is reduced.

At the physical point, \(\chit\) drops rapidly across the chiral crossover. Its steepest decrease occurs at \(T_{\rm pc}^{\chi_t}\simeq175.4\,\mathrm{MeV}\), close to the pseudocritical temperature \(T_{\rm pc}^{\sigma}\simeq176.2\,\mathrm{MeV}\) determined from the inflection point of the light-quark condensate. The mass scan underlying Fig.~\ref{fig:columbia} shows second-order behavior at the sampled points on the \(m_l=0\) axis and crossover behavior at all sampled points with \(m_l>0\). These results are compatible with recent continuum-oriented lattice studies of the chiral limit \cite{Cuteri:2021ikv,Dini:2021hug}.

The model thus connects vacuum pseudoscalar phenomenology, topological screening, and finite-temperature chiral dynamics. A limitation of this description emerges in the heavy-quark regime. The model does not determine \(\chi_{\rm YM}\) independently, and \(\chit\) fails to approach this limit as all quark masses increase.

A natural next step is to explore whether the model can be extended to describe both the Yang--Mills topological susceptibility and the glueball spectrum. Such an extension would provide a more comprehensive framework for testing the Witten--Veneziano relation and studying glueball--meson mixing.

\begin{acknowledgments}
This work is supported by the Hunan Provincial Natural Science Foundation of China (Grant No.2024JJ3004), the National Key Research and Development Program of China (Grant No.~2020YFC2201501), and the National Natural Science Foundation of China (Grants No.~12347103 and No.~11821505).
\end{acknowledgments}

\appendix
\section{Renormalization of the singlet axial current}
\label{app:singlet-current-ren}

In this appendix, we derive the counterterms for the singlet axial current, extract the corresponding decay constants, and establish the anomalous Ward identity.

\subsection{Ultraviolet expansion and counterterms}

The leading ultraviolet behavior of the singlet axial field is governed by
\begin{equation}
\begin{aligned}
&S_{0,\rm UV}^{(2)}
=\frac{1}{g_5^2}\int\dd^5x\,\sqrt{|g|}\,e^{-\Phi}
\\
&\qquad\left[-\frac14F_{MN}^0F^{0,MN}
+\frac12m_0^2(z)B_M^0B^{0,M}\right],
\end{aligned}
\label{eq:app-singlet-uv-action}
\end{equation}
where \(0\) denotes the flavor-singlet sector, UV refers to the terms governing its leading ultraviolet behavior, and \((2)\) indicates quadratic order in the fluctuations. The fields and effective mass are defined as
\begin{equation}
\begin{aligned}
B_M^0&=A_M^0-\partial_Ma,\\
m_0^2(z)&=\frac{2g_5^2Y_0^2(z)}{3},\\
F_{MN}^0&=\partial_MA_N^0-\partial_NA_M^0.
\end{aligned}
\end{equation}
The remaining interactions modify the subleading terms in the coupled expansions. Their associated counterterms do not directly contribute to the source-free decay constants, as shown below. In particular, the contribution of \(D_MX\) to the effective axial mass squared is \(\mathcal O(z^2)\).

Varying Eq.~\eqref{eq:app-singlet-uv-action} gives
\begin{align}
\nabla_M(e^{-\Phi}F^{0,MN})+e^{-\Phi}m_0^2B^{0,N}&=0,
\nonumber\\
\nabla_M(e^{-\Phi}m_0^2B^{0,M})&=0.
\label{eq:app-singlet-covariant-eom}
\end{align}
For the leading ultraviolet expansion, we set \(f=e^{-\Phi}=1\) and \(m_0^2=m_{0,\rm UV}^2\), where \(m_{0,\rm UV}^2\equiv\lim_{z\to0}m_0^2(z)\). For the background considered in Sec.~\ref{sec:model}, \(f-1\) and \(\Phi\) start at order \(z^4\); their corrections are retained in the full bulk equations. Using \(\eta_{\mu\nu}=\operatorname{diag}(1,-1,-1,-1)\), \(\partial_\eta^\mu=\eta^{\mu\nu}\partial_\nu\), and \(\Box_\eta=\eta^{\mu\nu}\partial_\mu\partial_\nu\), the equations in radial gauge become
\begin{align}
0={}&\partial_z\!\left[z^{-1}
(\partial_zB_\mu^0-\partial_\mu B_z^0)\right]
-m_{0,\rm UV}^2z^{-3}B_\mu^0
\nonumber\\
&\quad{}-z^{-1}(\Box_\eta B_\mu^0-\partial_\mu\partial_\eta^\nu B_\nu^0),
\nonumber\\
0={}&\partial_z(z^{-3}B_z^0)-z^{-3}\partial_\eta^\mu B_\mu^0.
\label{eq:app-singlet-component-eom}
\end{align}
Substituting \(B_\mu^0\propto z^r\) into the leading radial equation gives \(r(r-2)=m_{0,\rm UV}^2\), with roots \(r=-\delta,\,2+\delta\). Here \(\delta=\sqrt{1+m_{0,\rm UV}^2}-1\), so that \(m_{0,\rm UV}^2=\delta(\delta+2)\). We work in the range \(0<\delta<1\), for which the dual current operator is relevant \cite{Jimenez-Alba:2014iia}. This restriction also imposes a constraint on \(y_0\). Substituting a series expansion into Eq.~\eqref{eq:app-singlet-component-eom} then gives
\begin{align}
B_\mu^0={}&z^{-\delta}b_\mu
-\frac{z^{2-\delta}}{4\delta}
\left(\Box_\eta b_\mu
-\frac{2}{\delta+2}\partial_\mu\partial_\eta^\nu b_\nu\right)
\nonumber\\
&\quad{}+z^{2+\delta}\widetilde b_\mu+\cdots,
\nonumber\\
B_z^0={}&-\frac{z^{1-\delta}}{\delta+2}
\partial_\eta^\mu b_\mu+\cdots.
\label{eq:app-singlet-source-response}
\end{align}
Here \(b_\mu\) and \(\widetilde b_\mu\) denote the source and independent response coefficients, respectively; their indices are raised with \(\eta^{\mu\nu}\).

Integrating the variation by parts and imposing the bulk equations of motion leaves the following ultraviolet boundary term:
\begin{equation}
\begin{aligned}
\Pi_{0,\rm reg}^\mu
&\equiv\frac{\delta S_{0,\rm UV}^{(2)}}{\delta A_\mu^0(\epsilon)}
=\frac{\sqrt{|g|}e^{-\Phi}}{g_5^2}F^{0,z\mu}\bigg|_\epsilon\\
&=-\frac{\epsilon^{-1}}{g_5^2}\eta^{\mu\nu}
(\partial_zB_\nu^0-\partial_\nu B_z^0)\big|_\epsilon
\end{aligned}
\label{eq:app-singlet-regulated-momentum}
\end{equation}
in the leading pure-AdS limit. Substituting Eq.~\eqref{eq:app-singlet-source-response} into Eq.~\eqref{eq:app-singlet-regulated-momentum} gives
\begin{equation}
\begin{aligned}
&g_5^2\Pi_{0,\rm reg}^\mu
=\delta\epsilon^{-\delta-2}b^\mu
\\
&\qquad{}+\epsilon^{-\delta}
\left[
\frac{2-\delta}{4\delta}\Box_\eta b^\mu
-\frac{1}{2\delta}\partial_\eta^\mu\partial_\eta^\nu b_\nu
\right]+\cdots.
\end{aligned}
\label{eq:app-singlet-regulated-momentum-series}
\end{equation}
Matching these divergences with local gauge-invariant terms leads to the counterterm action
\begin{equation}
\begin{aligned}
S_{\rm ct}^{(2)}
&=\frac{1}{g_5^2}\int_{z=\epsilon}\dd^4x\,
\sqrt{|\gamma|}\,e^{-\Phi}
\Biggl[-\frac{\delta}{2}B_\mu^0B^{0,\mu}
\\
&\qquad{}-\frac{(\nabla_\mu B^{0,\mu})^2}{4(\delta+2)}
+\frac{F_{\mu\nu}^0F^{0,\mu\nu}}{8\delta}
\Biggr]+S_{\rm ct,sub}^{(2)}.
\end{aligned}
\label{eq:app-singlet-current-counterterms}
\end{equation}
All contractions and covariant derivatives in this boundary functional are defined with respect to the induced metric \(\gamma_{\mu\nu}=\epsilon^{-2}\eta_{\mu\nu}\). Varying with respect to \(A_\mu^0\) gives
\begin{equation}
\begin{aligned}
&g_5^2\frac{\delta S_{\rm ct}^{(2)}}{\delta A_\mu^0(\epsilon)}
=\sqrt{|\gamma|}
\Bigg[-\delta e^{-\Phi}B^{0,\mu}
\\
&\qquad{}+\frac{\nabla^\mu(e^{-\Phi}\nabla_\nu B^{0,\nu})}{2(\delta+2)}
\\
&\qquad{}-\frac{\nabla_\nu(e^{-\Phi}F^{0,\nu\mu})}{2\delta}\Bigg]
+g_5^2\frac{\delta S_{\rm ct,sub}^{(2)}}{\delta A_\mu^0(\epsilon)}.
\end{aligned}
\label{eq:app-singlet-counterterm-variation}
\end{equation}
Substituting Eq.~\eqref{eq:app-singlet-source-response} into the variations of the three displayed counterterms yields
\begin{equation}
\begin{aligned}
&g_5^2\left(
\frac{\delta S_{\rm ct}^{(2)}}{\delta A_\mu^0(\epsilon)}
-\frac{\delta S_{\rm ct,sub}^{(2)}}{\delta A_\mu^0(\epsilon)}\right)_{\rm div}
\\
&\quad{}=-\delta\epsilon^{-\delta-2}b^\mu
\\
&\quad{}-\epsilon^{-\delta}\left[
\frac{2-\delta}{4\delta}\Box_\eta b^\mu
-\frac{1}{2\delta}
\partial_\eta^\mu\partial_\eta^\nu b_\nu\right].
\end{aligned}
\end{equation}
These contributions cancel both divergent orders in Eq.~\eqref{eq:app-singlet-regulated-momentum-series}. The three displayed coefficients in Eq.~\eqref{eq:app-singlet-current-counterterms} agree with Ref.~\cite{Jimenez-Alba:2014iia} after translating between the radial-coordinate and metric-signature conventions.

The displayed terms subtract the divergences derived above. Additional local counterterms associated with the coupled quark and topological fields are included in \(S_{\rm ct,sub}^{(2)}\). Their contributions vanish in the source-free decay-constant limit considered below, although they may be required to cancel divergences in the presence of nonzero boundary sources.

\subsection{Singlet decay constants}

The boundary source coupled to the singlet current is the coefficient \(b_\mu\) of the leading ultraviolet branch, \(A_\mu^0(\epsilon)=\epsilon^{-\delta}b_\mu+\cdots\). With the independent pseudoscalar sources held fixed, a variation \(\delta b_\mu\) therefore induces \(\delta A_\mu^0(\epsilon)=\epsilon^{-\delta}\delta b_\mu+\cdots\). The current can consequently be obtained from the variation with respect to the cutoff field:
\begin{equation}
\left\langle\mathcal J_A^{0,\mu}\right\rangle
=\lim_{\epsilon\to0}\epsilon^{-\delta}
\frac{\delta(S^{(2)}+S_{\rm ct}^{(2)})}
{\delta A_\mu^0(\epsilon)}
\label{eq:app-current-source-variation}
\end{equation}

The decay constants in the main text are defined using the finite current convention
\begin{equation}
\begin{aligned}
J_{A,R}^{0,\mu}(\mu)&=\mu^{-\delta}\mathcal J_A^{0,\mu},
\\
\langle0|J_{A,R}^{0,\mu}(0;\mu)|P(p)\rangle&=ip^\mu f_P^0(\mu).
\end{aligned}
\label{eq:app-singlet-finite-matching}
\end{equation}
Thus, the factors \(\epsilon^{-\delta}\) and \(\mu^{-\delta}\) arise, respectively, from the ultraviolet source behavior and the adopted finite current convention. These definitions lead to
\begin{equation}
ip^\mu f_P^0(\mu)=\mu^{-\delta}\lim_{\epsilon\to0}\epsilon^{-\delta}
\left\langle0\left|\Pi_{0,\rm reg}^\mu+
\frac{\delta S_{\rm ct}^{(2)}}{\delta A_\mu^0(\epsilon)}
\right|P(p)\right\rangle.
\label{eq:app-singlet-full-current-matrix-element}
\end{equation}

To evaluate this expression, we consider a source-free normalizable meson mode, \(P=\eta,\eta'\). For nonzero quark masses, the profiles satisfy \(\eta_P^0,\eta_P^8,\varphi_P^8=\mathcal O(z^2)\) and \(a_P=\mathcal O(z^4)\). The coupled equations then give the following singlet expansion:
\begin{equation}
\varphi_P^0=c_P^0z^{2+\delta}+j_{P,4}^0z^4+\cdots.
\label{eq:app-singlet-mode-expansion}
\end{equation}
The coefficient \(j_{P,4}^0\) is fixed by the coupled equations, whereas \(c_P^0\) is the independent singlet response.

The normalization in Eq.~\eqref{eq:decay-norm-singlet} fixes \(\langle0|P(x)|P(p)\rangle=e^{-ip\cdot x}\) for the four-dimensional meson field. Since \(A_\mu^0=\partial_\mu\varphi^0\) and \(B_\mu^0=A_\mu^0-\partial_\mu a\), differentiating the plane wave gives
\begin{equation}
\begin{aligned}
\langle0|A_\mu^0(0,z)|P(p)\rangle&=-ip_\mu\varphi_P^0(z),\\
\langle0|B_\mu^0(0,z)|P(p)\rangle&=-ip_\mu(\varphi_P^0-a_P).
\end{aligned}
\label{eq:app-singlet-bulk-matrix-elements}
\end{equation}

For this longitudinal mode, \(F_{\mu\nu}^0=0\). After multiplication by \(\epsilon^{-\delta}\), the divergence-squared counterterm contributes \(\mathcal O(\epsilon^2)\), whereas the corrections induced by the quark background vanish at least as fast as \(\epsilon^{2-\delta}\). The dilaton corrections are further suppressed. Counterterms without derivatives that depend on the relative phase do not contribute to the variation with respect to \(A_\mu^0\). Thus, only the radial momentum and the \(B^2\) counterterm survive in Eq.~\eqref{eq:app-singlet-full-current-matrix-element}. Substituting Eqs.~\eqref{eq:app-singlet-regulated-momentum} and \eqref{eq:app-singlet-counterterm-variation} into Eq.~\eqref{eq:app-singlet-full-current-matrix-element}, and evaluating the bulk-field matrix elements using Eq.~\eqref{eq:app-singlet-bulk-matrix-elements}, gives the two surviving contributions. The two minus signs in each contribution, arising from the functional derivative and from the factor \(-ip_\mu\), combine to give a positive coefficient of \(ip^\mu\). Consequently, Eq.~\eqref{eq:app-singlet-full-current-matrix-element} reduces to
\begin{equation}
\begin{aligned}
&f_P^0(\mu)
=\frac{\mu^{-\delta}}{g_5^2}\lim_{\epsilon\to0}\epsilon^{-\delta}
\\
&\qquad\Big[e^{A-\Phi}\partial_z\varphi_P^0
+\delta e^{2A-\Phi}(\varphi_P^0-a_P)
\Big]_{z=\epsilon}.
\end{aligned}
\label{eq:app-singlet-current-cutoff}
\end{equation}

In Eq.~\eqref{eq:app-singlet-current-cutoff}, the two retained terms contribute \((2+\delta)c_P^0\epsilon^\delta\) and \(\delta c_P^0\epsilon^\delta\), respectively. After multiplication by \(\epsilon^{-\delta}\), the \(z^4\) terms contribute \(\mathcal O(\epsilon^{2-\delta})\) and therefore vanish as \(\epsilon\to0\). We thus obtain
\begin{equation}
f_P^0(\mu)
=\frac{(2+\delta)+\delta}{g_5^2}\mu^{-\delta}c_P^0
=\frac{2\nu}{g_5^2}\mu^{-\delta}c_P^0,
\label{eq:app-singlet-decay-result}
\end{equation}
which reproduces Eq.~\eqref{eq:singlet-decay-renormalized}. The result is quoted at \(\mu=1\,\mathrm{GeV}\), using the finite current convention defined in Eq.~\eqref{eq:app-singlet-finite-matching}.

\subsection{Anomalous singlet Ward identity}
\label{app:ward-identity}

The equation of motion for \(A_z^0\), obtained before imposing \(A_z^0=A_z^8=0\), gives the radial constraint
\begin{equation}
\begin{aligned}
0={}&fe^{3A-\Phi}
\left(\mathbf e_0^T\mathbf M_{08}^2\partial_z\vec\eta
+\frac{Y_0^2}{3}\partial_z a\right)
\\
&\quad{}+\frac{e^{A-\Phi}}{2g_5^2}
\left(\partial_t\partial_zA_t^0
-f\sum_{i=1}^3\partial_i\partial_zA_i^0\right).
\end{aligned}
\label{eq:app-ward-general-constraint}
\end{equation}
The first term originates from the radial kinetic terms of the scalar fields, while the second comes from the gauge kinetic term.

To express this constraint in terms of boundary operators, we first write the regulated variations of the full quadratic action:
\begin{equation}
\begin{aligned}
\frac{\delta S^{(2)}}{\delta A_\mu^0(\epsilon)}
&=\left.\frac{\sqrt{|g|}e^{-\Phi}}{g_5^2}F^{0,z\mu}\right|_\epsilon,\\
\frac{\delta S^{(2)}}{\delta\eta^0(\epsilon)}
&=\left.2fe^{3A-\Phi}\mathbf e_0^T\mathbf M_{08}^2
\partial_z\vec\eta\right|_\epsilon,\\
\frac{\delta S^{(2)}}{\delta a(\epsilon)}
&=\left.\frac{2fe^{3A-\Phi}Y_0^2}{3}\partial_z a\right|_\epsilon.
\end{aligned}
\end{equation}
Using the metric in Eq.~\eqref{eq:ads-black-hole-metric}, the temporal and spatial gauge-field variations become
\begin{equation}
\begin{aligned}
\frac{\delta S^{(2)}}{\delta A_t^0(\epsilon)}
&=-\left.\frac{e^{A-\Phi}}{g_5^2}\partial_z A_t^0\right|_\epsilon,
\\
\frac{\delta S^{(2)}}{\delta A_i^0(\epsilon)}
&=\left.\frac{fe^{A-\Phi}}{g_5^2}\partial_z A_i^0\right|_\epsilon.
\end{aligned}
\end{equation}
Since the background depends only on \(z\), the divergence of these boundary variations is
\begin{equation}
\begin{aligned}
&-\partial_\mu\frac{\delta S^{(2)}}{\delta A_\mu^0(\epsilon)}
\\
&\quad{}=\left.\frac{e^{A-\Phi}}{g_5^2}
\left(\partial_t\partial_z A_t^0
-f\sum_{i=1}^3\partial_i\partial_z A_i^0\right)\right|_\epsilon.
\end{aligned}
\end{equation}
Combining this expression with the scalar variations gives twice the radial constraint:
\begin{equation}
-\partial_\mu\frac{\delta S^{(2)}}{\delta A_\mu^0(\epsilon)}
+\frac{\delta S^{(2)}}{\delta\eta^0(\epsilon)}
+\frac{\delta S^{(2)}}{\delta a(\epsilon)}=0.
\label{eq:app-bulk-ward-identity}
\end{equation}
Thus, the vanishing of this combination follows directly from the \(A_z^0\) equation of motion, with \(f(z)\) retained throughout, rather than from an additional infrared condition on an integration constant.

The counterterms are invariant under \(\delta A_\mu^0=\partial_\mu\alpha^0\) and \(\delta\eta^0=\delta a=\alpha^0\). Their variation is therefore
\begin{equation}
\begin{aligned}
0=\delta_\alpha S_{\rm ct}^{(2)}
&=\int d^4x\Bigg[
\frac{\delta S_{\rm ct}^{(2)}}{\delta A_\mu^0}\partial_\mu\alpha^0
\\
&\quad{}+\left(\frac{\delta S_{\rm ct}^{(2)}}{\delta\eta^0}
+\frac{\delta S_{\rm ct}^{(2)}}{\delta a}\right)\alpha^0
\Bigg].
\end{aligned}
\end{equation}
Taking \(\alpha^0(x)\) to have compact support, integrating the first term by parts, and using the arbitrariness of \(\alpha^0\) gives
\begin{equation}
-\partial_\mu\frac{\delta S_{\rm ct}^{(2)}}{\delta A_\mu^0}
+\frac{\delta S_{\rm ct}^{(2)}}{\delta\eta^0}
+\frac{\delta S_{\rm ct}^{(2)}}{\delta a}=0.
\label{eq:app-counterterm-ward-identity}
\end{equation}

Adding Eqs.~\eqref{eq:app-bulk-ward-identity} and \eqref{eq:app-counterterm-ward-identity} gives the Ward identity for the subtracted action \(S^{(2)}+S_{\rm ct}^{(2)}\) at any finite cutoff. Taking the ultraviolet limit then yields Eq.~\eqref{eq:ward-identity}.

\section{Renormalization of the topological susceptibility}
\label{app:chi-ren}
\setlength{\abovedisplayskip}{6pt plus 2pt minus 2pt}
\setlength{\belowdisplayskip}{6pt plus 2pt minus 2pt}

This appendix derives the ultraviolet subtraction and the finite expression for the topological susceptibility used in Sec.~\ref{sec:topology}.

\subsection{Ultraviolet solution and divergent terms}

We retain \(H_{22}(0,0)=h_{20}\) throughout the derivation and set \(h_{20}=1\) at the end, while imposing \(H_{12}(0,0)=H_{42}(0,0)=0\). For nonzero quark masses, let \(\mathcal U_{(3)}\) and \(\mathcal U_{(4)}\) denote the coefficients of \(z^3\) and \(z^4\), respectively, in the ultraviolet expansion of the anomaly kernel \(\mathcal U(z)\):
\begin{align}
\mathcal U_{(3)}
&=\frac34\gdet m_sm_l^2y_0^3\zeta^3,\\
\mathcal U_{(4)}
&=A_4-\frac38\gdet^2m_l^2(2m_s^2+m_l^2)y_0^6\zeta^4,
\label{eq:app-chi-kernel-expansion}\\
A_4&=\frac32\glog(m_s^2+2m_l^2)^2\zeta^4.
\end{align}
The coupled phase equations then yield the following ultraviolet expansions:
\begin{equation}
H_{12}(0,z)
=-\frac{\gdet h_{20}y_0^3\zeta}{2m_s}
(m_l^2+2m_s^2)z+\cdots,
\label{eq:app-chi-phase-response}
\end{equation}
\begin{equation}
H_{22}(0,z)
=h_{20}+h_{23}z^3+
\left[h_{24}^{(\log)}\log z+h_{24}\right]z^4+\cdots,
\end{equation}
\begin{equation}
H_{42}(0,z)
=\frac{\gdet h_{20}y_0^3\zeta}{\sqrt2\,m_s}
(m_l^2-m_s^2)z+\cdots,
\label{eq:app-chi-octet-response}
\end{equation}
where
\begin{equation}
h_{23}=\frac{\mathcal U_{(3)}h_{20}}{y_0^2},
\qquad
h_{24}^{(\log)}=-\frac{3A_4h_{20}}{4y_0^2}.
\label{eq:app-chi-local-topological-coefficients}
\end{equation}
The coefficient \(h_{24}\) is determined by the full boundary-value problem.

Substituting these expansions into the boundary action given in Sec.~\ref{sec:topology} yields
\begin{equation}
\begin{aligned}
\mathcal B_{aa}^{\rm reg}(\epsilon)
={}&\frac{\mathcal U_{(3)}h_{20}^2}{\epsilon}
-A_4h_{20}^2\log\epsilon
\\
&{}+\frac43y_0^2h_{20}h_{24}-\frac14A_4h_{20}^2
\\
&{}+(A_4-\mathcal U_{(4)})h_{20}^2+o(1).
\end{aligned}
\label{eq:app-chi-regulated-kernel}
\end{equation}
Here and below, \(o(1)\) denotes terms that vanish as \(\epsilon\to0\). The last finite term originates from the quark-phase boundary contribution.

\subsection{Counterterms and finite susceptibility}

The counterterm action that cancels the divergences is
\begin{equation}
\begin{aligned}
&S_{\rm ct}^{(2)}
=\int_{z=\epsilon}\dd^4x\,\sqrt{|\gamma|}e^{-\Phi}
\biggl[-6\gdet Y_0^3\det\langle X\rangle
\\
&\quad{}+24\glog
\bigl[\Tr(\langle X\rangle\langle X\rangle^\dagger)\bigr]^2
\log\epsilon
\biggr](\eta^0-a)^2.
\end{aligned}
\label{eq:app-Sct}
\end{equation}
Substituting the ultraviolet field expansions into the counterterm gives
\begin{equation}
\begin{aligned}
\mathcal B_{aa,\mathcal U}^{\rm ct}
={}&-\frac{\mathcal U_{(3)}h_{20}^2}{\epsilon}
+A_4h_{20}^2\log\epsilon
\\
&{}-(A_4-\mathcal U_{(4)})h_{20}^2+o(1).
\end{aligned}
\label{eq:app-chi-counterterm-kernel}
\end{equation}
Adding this contribution cancels the divergences in Eq.~\eqref{eq:app-chi-regulated-kernel}.

After the divergences have been cancelled, there remains the freedom to add finite local counterterms \cite{Martelli:2002sp}. We retain the following term, with its coefficient \(b_{\rm ct}\) determined phenomenologically:
\begin{equation}
S_{\rm ct,fin}^{(2)}
=\int_{z=\epsilon}\dd^4x\,\sqrt{|\gamma|}e^{-\Phi}
b_{\rm ct}\Tr\!\left[|X|^4\right](\eta^0-a)^2.
\label{eq:app-Sct-fin}
\end{equation}
Since \(\Tr[|\langle X\rangle|^4] =\zeta^4(2m_l^4+m_s^4)\epsilon^4/16+\cdots\), this term contributes
\begin{equation}
\mathcal B_{aa,\rm fin}^{\rm ct}
=\frac{b_{\rm ct}h_{20}^2}{16}\zeta^4(2m_l^4+m_s^4)+o(1).
\end{equation}
The renormalized kernel is therefore
\begin{equation}
\begin{aligned}
\mathcal B_{aa}^{\rm ren}(0)
&=\lim_{\epsilon\to0}
\left[
\mathcal B_{aa}^{\rm reg}
+\mathcal B_{aa,\mathcal U}^{\rm ct}
+\mathcal B_{aa,\rm fin}^{\rm ct}
\right]\\
&=\frac43y_0^2h_{20}h_{24}-\frac14A_4h_{20}^2
\\
&\quad{}+\frac{b_{\rm ct}h_{20}^2}{16}\zeta^4(2m_l^4+m_s^4).
\end{aligned}
\label{eq:app-chi-renormalized-kernel}
\end{equation}
For the normalized source column, \(h_{20}=1\), the quadratic action takes the form
\begin{equation}
S_{\rm ren}^{(2)}
=\int\frac{\dd^4q}{(2\pi)^4}\,
a_0(-q)\mathcal B_{aa}^{\rm ren}(q)a_0(q).
\end{equation}
Taking the second functional derivative of this quadratic action gives \(\Pi_{J_aJ_a}^{\rm ren}=2\mathcal B_{aa}^{\rm ren}\). Using \(J_a=\sqrt6\,Q\), the susceptibility is
\begin{equation}
\chit=-\Pi_{QQ}^{\rm ren}(0)
=-\frac13\mathcal B_{aa}^{\rm ren}(0),
\end{equation}
or, explicitly,
\begin{equation}
\begin{aligned}
\chit={}&-\frac49h_{20}h_{24}y_0^2
\\
&{}+\frac18h_{20}^2\glog\zeta^4(m_s^2+2m_l^2)^2
\\
&{}-\frac{b_{\rm ct}h_{20}^2}{48}\zeta^4(2m_l^4+m_s^4).
\end{aligned}
\label{eq:app-chi-ren-finite}
\end{equation}
Setting \(h_{20}=1\) gives the expression used in the numerical calculations. The fitted value of \(b_{\rm ct}\) is kept fixed in both the quark-mass and temperature scans.

\clearpage
\bibliography{Refs}

\end{document}